\RequirePackage{amsmath}
\documentclass[runningheads]{llncs}
\usepackage[T1]{fontenc}
\usepackage{newtxtext}       % 
\usepackage[varvw]{newtxmath}       % selects Times Roman as basic font
\usepackage{adjustbox} % In die Präambel einbinden

\usepackage{array}
\usepackage{graphicx}
\usepackage{cite}
\usepackage{algorithmic}
\usepackage{textcomp}
\usepackage{xcolor}
\usepackage{orcidlink}
\usepackage{comment}
\usepackage{multicol}
\usepackage{enumitem}
\usepackage{booktabs}
\usepackage{hyperref}
\usepackage{multirow}
\usepackage{csquotes}
\usepackage{tasks}
\usepackage{framed}
\usepackage{changepage}
\usepackage[nameinlink]{cleveref}
\definecolor{speziPurple}{RGB}{79, 59, 126}
\definecolor{formalshade}{gray}{0.96}
\usepackage[most]{tcolorbox}\newtcolorbox{graybox}{
enhanced, breakable,
size=fbox,
frame hidden, boxrule=0pt,
sharp corners,
boxsep=6pt,
colback=formalshade,
borderline west={1.5pt}{0pt}{speziPurple}
}
\definecolor{orcidlogocol}{HTML}{A6CE39}
\def\BibTeX{{\rm B\kern-.05em{\sc i\kern-.025em b}\kern-.08em
    T\kern-.1667em\lower.7ex\hbox{E}\kern-.125emX}}

\newcolumntype{C}[1]{>{\centering\arraybackslash}p{#1}}
\newtcolorbox{singleRQ}[1]{
  colback=gray!5,
  colframe=gray!50,
  boxrule=0.4pt,
  arc=2pt,
  fonttitle=\bfseries,
  title={#1}
}

\newenvironment{summary}{%
  \vspace{-5pt}\par
  \MakeFramed{\advance\hsize-\width\FrameRestore}%
  \noindent\hspace{-4.55pt}% disable indenting first paragraph
  \begin{adjustwidth}{}{4pt}%
}{%
  \end{adjustwidth}\endMakeFramed%
}

\newif\ifopt

\begin{document}
%
%\title{Operationalizing Human Values through UX Metrics}
%\title{Mapping Human Values to UX Factors and Metrics}
\title{Bridging Human Values and UX Metrics through Expert Perspectives}

\author{Elisa Schmid\orcidlink{0009-0006-2498-9986} \and
Jakob Droste\orcidlink{0000-0001-8746-6329} \and
Hannah Deters\orcidlink{0000-0001-9077-7486} \and
Kurt Schneider\orcidlink{0000-0002-7456-8323}}

\authorrunning{E. Schmid et al.}

\institute{Software Engineering Group, Leibniz University Hannover, 30169 Hannover, Germany
\email{\{elisa.schmid, jakob.droste, hannah.deters, kurt.schneider\}@inf.uni-hannover.de}}

\begin{comment}
\newcommand{\linebreakand}{%
  \end{@IEEEauthorhalign}
  \hfill\mbox{}\par
  \mbox{}\hfill\begin{@IEEEauthorhalign}
}

\author{\IEEEauthorblockN{Elisa Schmid\orcidlink{0009-0006-2498-9986}}
\IEEEauthorblockA{\textit{Software Engineering Group} \\
\textit{Leibniz University Hannover}\\
Hannover, Germany \\
elisa.schmid@inf.uni-hannover.de}
\and
\IEEEauthorblockN{Jakob Droste\orcidlink{0000-0001-8746-6329}}
\IEEEauthorblockA{\textit{Software Engineering Group} \\
\textit{Leibniz University Hannover}\\
Hannover, Germany \\
jakob.droste@inf.uni-hannover.de}
\and
\IEEEauthorblockN{Hannah Deters\orcidlink{0000-0001-9077-7486}}
\IEEEauthorblockA{\textit{Software Engineering Group} \\
\textit{Leibniz University Hannover}\\
Hannover, Germany \\
hannah.deters@inf.uni-hannover.de}
\linebreakand
\IEEEauthorblockN{Kurt Schneider\orcidlink{0000-0002-7456-8323}}
\IEEEauthorblockA{\textit{Software Engineering Group} \\
\textit{Leibniz University Hannover}\\
Hannover, Germany \\
kurt.schneider@inf.uni-hannover.de}
}
\end{comment}

\newcommand\copyrighttext{%
\footnotesize \textcopyright~2027 Springer. This document is a preprint. Personal use of this material is permitted.
Permission from Springer must be obtained for all other uses, in any current or future
media, including reprinting/republishing this material for advertising or promotional
purposes, creating new collective works, for resale or redistribution to servers or
lists, or reuse of any copyrighted component of this work in other works. DOI: not yet available
}
\newcommand\copyrightnotice{%
\begin{tikzpicture}[remember picture,overlay]
\node[anchor=north,yshift=-12pt] at (current page.north) {\fbox{\parbox{\dimexpr\textwidth-\fboxsep-\fboxrule\relax}{\copyrighttext}}};
\end{tikzpicture}%
}

\maketitle

\copyrightnotice
\vspace{-2ex}

\begin{abstract} % 150 bis 200 ~Stand: 200 inkl. Überschriften
\textbf{[Motivation]}
Software governs everyday life, affecting users through messaging, service, or medical diagnostic software. The increased volume of software interactions creates expectations for high-quality software, making user acceptance increasingly important.
\textbf{[Problem]}
Aligning users' values with system design can increase acceptance. However, an approach to quantify the degree to which values are addressed is still needed. Additionally, it remains unclear which design choices shape users’ perceptions of values during usage. Contemporary research revealed that practitioners integrate human values using User Experience (UX) methods. Human values and UX both aim to satisfy users' needs. Established UX metrics could therefore indicate human value perception. This may be especially true for UX metrics because of overlapping terminology (e.g., Stimulation, Helpfulness).
\textbf{[Results]}
We conducted a literature review identifying 95 metrics for measuring 24 UX factors. We also mapped 19 UX factors to the ten Schwartz values via a survey and two rounds of interviews, using feedback from six experts. For example, all experts found that \textit{Self-Direction} correlates with \textit{Flexibility}.
\textbf{[Contribution]}
We provide a catalog of UX metrics mapped to their corresponding UX factors and a mapping to human values based on expert feedback, yielding candidate metrics for assessing the perception of human values in software. 
\end{abstract}


%15 Seiten inkl. Ref
\section{Introduction}
In recent years, an increasing number of incidents have shown that companies’ disregard for users’ values can lead to losses, either through sanctions or the loss of customers. Examples include the case of the period and pregnancy tracking app Flo~\footnote{ J. Stempel, “Google, Flo Health to pay \$56 million in period-tracking app privacy case,” accessed: 2026-11-12.
Available: \href{https://www.reuters.com/sustainability/boards-policy-regulation/google-flo-health-pay-56-million-period-tracking-app-privacy-case-2025-09-25/}{www.reuters.com}} or the Volkswagen emissions scandal~\cite{guidaraLessonsVolkswagenEmissions2025}. In contrast, incorporating human values into the design of socio-technical or cyber-physical systems can strengthen user acceptance~\cite{shahinOperationalizingHumanValues2022b,  pfisterHM-Req2026}.
Therefore, systematically integrating and considering human values is essential to user-centered software design. However, the ambiguous definition and subjective perception of human values make it difficult to establish a uniform procedure for collecting, documenting, and measuring them~\cite{wohlrabSupportingValueAwareSoftware2025}.
In a practitioner survey, Schmid et al.~\cite{HowValueAwareSchmid2026} found that many companies—even if they are not averse to integrating human values—initially rely on established user experience (UX) methods such as personas, user stories, or user journeys to implement them. Identifying potential links between human values and UX factors, and thereby to UX metrics, could help make human values measurable. More importantly, it would enable industry practitioners to consider human values during development, without implementing an entirely new technique or process. User experience describes users' subjective perceptions of software~\cite{Hassenzahl2014User, Allam2013User}. Interview guides and questionnaires have long been used to measure users' experiences~\cite{Alves2014State}. In software engineering, both human values and participatory approaches such as UX methods aim to prioritize the user and their needs~\cite{whittleCaseHumanValues2021f}. It therefore stands to reason that some metrics used to measure UX factors should be able to measure the perception of human values. This is underlined by the overlapping terminology and definitions, for example, \textit{social influence} and \textit{influence on people and events} or \textit{enjoyment in life} and \textit{fun}~\cite{schwartzOverviewSchwartzTheory2012h, hinderks2019applicability}.
In our work, we first conducted a literature review to compile a list of UX factors and applicable metrics. We then used a survey and two rounds of interviews with six experts in the fields of UX or human values to identify prominent connections between the UX factors~\cite{hinderks2019applicability} and Schwartz’s ten basic human values~\cite{schwartzOverviewSchwartzTheory2012h}. Validating these promising connections is not the goal of this paper. Our work aims to gain initial, expert-informed insights into which UX factors may be related to which human values. Through this initial assessment, we aim to identify the most prominent connections so that they can be validated in the next step with additional studies. However, our results can already be used to select human values relevant to one’s own project and to determine the metrics associated with UX factors for measuring human values. This could be especially helpful for companies that already use UX metrics and want to start incorporating human values into their development process.
The remainder of this paper is structured as follows: First, in \autoref{sec:background}, we briefly introduce the topics of human values and UX. Next, we explain our approach to the literature review in \autoref{sec:SLR} and our methodological approach in \autoref{sec:Methodik}. We present the results of our study in \autoref{sec:Results} and discuss them in \autoref{sec:Discussion}. The paper concludes with the discussion of the threats to the validity of our research in \autoref{sec:Threats}.

\section{Background and Related Work} \label{sec:background}

\subsection{User Experience}
User experience describes a system of hedonic and pragmatic attributes that covers the overall experience users have when interacting with a software product~\cite{Lachner2016Quantified, Allam2013User}. Pragmatic characteristics address technical and task-based product qualities such as functionality and usability~\cite{Hassenzahl2006User}. Hedonic aspects enrich these qualities with more emotion-based elements such as stimulation, identification, and emotional responses~\cite{Allam2013User}. Because UX also considers these non-task-based product characteristics, it is highly user-dependent. Nielsen~\cite{Nielsen2017A100-Year} argues that it is precisely this user-centered approach that will cause UX to continue gaining relevance in the coming years. He argues that the best way to increase human productivity is to develop products that \textit{augment the human mind}~\cite{Nielsen2017A100-Year}, which is only possible if the system is designed with the user in mind.

There are many different approaches to measuring user experience, such as observational studies, think-aloud studies, and interview studies~\cite{Alves2014State}. Another well-established method for measuring UX is questionnaires~\cite{Alves2014State,Lachner2016Quantified}.
However, given that there is no consensus on exactly what constitutes UX, there is no single standardized questionnaire for UX. Instead, many different questionnaires are tailored to specific use cases~\cite{hinderks2019applicability, Lachner2016Quantified}. Hinderks et al.\cite{hinderks2019applicability} analyzed 13 of these questionnaires and identified 24 distinct UX factors based on them (25 including "overall" UX). These factors reflect various UX facets and are therefore used in this study to represent UX.

\subsection{Human Values in Requirements Engineering}
Human values are a concept from psychology that has long been used in human-centered design~\cite{detweilerValueStoriesPuttingc, friedmanValueSensitiveDesign2013c}. A person’s prioritization of human values influences how they behave, make decisions, and assess situations~\cite{schwartzOverviewSchwartzTheory2012h}. How individual human values are prioritized depends on the experiences a person has had or has not had~\cite{schwartzOverviewSchwartzTheory2012h}. Because human values are subjective and hard to define, researchers use various models~\cite{shahinOperationalizingHumanValues2022b}. To identify human values, researchers often use Friedman's model~\cite{friedmanValueSensitiveDesign2013c} (part of values-sensitive design), Schwartz's model~\cite{schwartzOverviewSchwartzTheory2012h} (originating in psychology), or Hofstede's model~\cite{maherDiagnosingChangingOrganizational2000}. Depending on the intended purpose of a values model, different models may be more or less suitable~\cite{shahinOperationalizingHumanValues2022b}. Schwartz's ten basic human values model applies across cultures, countries, and domains~\cite{schwartzOverviewSchwartzTheory2012h}. The model includes the following human values: 
\begin{tasks}[
  style=itemize,
  item-indent=10pt,   
  label-width=1em,
  label-offset=0pt,
  column-sep=0pt,
  label=\textbullet
](5)
  \task Power
  \task Achievement 
  \task Hedonism
  \task Stimulation
  \task Self-direction
  \task Universalism 
  \task Benevolence
  \task Tradition
  \task Conformity
  \task Security
\end{tasks}

Several methods already exist for incorporating human values into software development. These methods often focus on specific areas of requirements engineering, such as the elicitation~\cite{sjokvistElicitingHumanValues2019f} or documentation~\cite{schmidTranslatingHumanValues2027} of human values. For example, Winter et al.~\cite{winterMeasuringHumanValues2018c} present Value-Q-Sort as a way to systematically discuss human values relevant to stakeholders. Iqbal et al.~\cite{iqbalIdentificationHumanValues2024a} integrate human values into traditional goal modeling, and Detweiler et al.~\cite{detweilerValueStoriesPuttingc} combine human values with user stories to discuss them with stakeholders and document them for later stages. Nurkka et al.~\cite{nurkkaCapturingUsersPerceptions2009} presented a sentence-completion tool to measure user experience through perceived values and emotions during use. Although some methods measure human values in software or software processes, there are virtually no concrete metrics for this as of yet~\cite{shahinOperationalizingHumanValues2022b}.

\section{Literature Review} \label{sec:SLR}
The first contribution of our research is a catalog of UX questionnaires, mapped to the UX factors that they measure. This artifact was produced by first identifying UX questionnaires through a literature review and then mapping them to known UX factors. The literature review used to identify the UX questionnaires was conducted in a preceding study as part of a Bachelor's thesis~\cite{schmöe2026erarbeitung}. The following analysis and subsequent mapping of the questionnaires to the corresponding UX factors were conducted by an author of this paper, who is experienced in UX and software quality research. Because it cannot be feasibly visualized in this paper, the questionnaire catalog is provided in table format in our supplementary material~\cite{schmid_droste_deters_schneider_2026}.

\subsection{Starting Point}
The starting point for the literature review was a paper by Hinderks et al.~\cite{hinderks2019applicability}, who identified 24 distinct UX factors from 13 UX questionnaires. We decided to use this work as a foundation for our research, as it (1) provides an overview and definitions of the UX factors that are commonly examined in UX research, and (2) offers an initial overview of established UX metrics, making it an effective starting point for a snowball search. Since Hinderks et al.~\cite{hinderks2019applicability} covered only 13 questionnaires, and because their work predates 2020, we extended their findings through a snowball search and a supplementary database search. 

\subsection{Snowball Search}
The snowball search was conducted following the guidelines of Wohlin~\cite{wohlin2014guidelines}. Since the starting point work of Hinderks et al.~\cite{hinderks2019applicability} already reported pooled findings from previous work, we determined that forward snowballing was sufficient. This process applied the following inclusion (IC) and exclusion (EX) criteria:

\begin{itemize} [leftmargin=1.27cm, align=left, labelsep=5pt]
    \item[IC1] The work must discuss at least one metric that may be reasonably used to evaluate user experience. Parts of questionnaires are also accepted.
    \item[EC1] The work must be available in English or German.
    \item[EC2] The work must be available to our research institution.
\end{itemize}

\textit{Google Scholar}'s \enquote{cited by} feature was used to identify the works that reference Hinderks et al.~\cite{hinderks2019applicability}, as required for forward snowballing. The initial search yielded 96 research works. After manually applying the IC and ECs to the papers' titles and abstracts, we excluded 37 works, leaving 57 works for further reading. From these 57 works, we identified, examined, and added to the catalog all works that used or described UX metrics. 45 works included sufficiently detailed descriptions of UX metrics. We stopped snowballing after one step because the identified UX metrics showed a noticeable bias toward a kind of saturation. As such, we determined that a targeted database search was a more suitable alternative.

\subsection{Database Search}
The supplementary database search used the following search string on \textit{Google Scholar}:
\begin{graybox}
    {
    \hyphenpenalty=10000
    \exhyphenpenalty=10000
    \sloppy
    \looseness=-1
    user experience AND (computer science OR software engineering OR human  computer interaction) AND (intitle:metric OR intitle:measuring) AND (intitle:trust OR intitle:Originality OR intitle:craftsmanship OR intitle:immersion OR intitle:convenience OR intitle:simplicity OR intitle:intuitive OR intitle:novelty OR intitle:flexibility OR intitle:controllability OR intitle:stimulation OR intitle:fun)) -ai \par
    }
\end{graybox}

The search string combined UX with software development, measurement, and previously underrepresented UX factors. Because our research focused on the human-centered evaluation of systems, we excluded works that evaluate UX using AI rather than traditional metrics involving human feedback. To align the database search with the snowballing search, we excluded publications older than five years. The database search yielded 89 results, which were reduced to 32 works using the IC and ECs. 11 works contained sufficiently well-documented UX metrics and were thus added to the catalog.

\subsection{Findings}
Table~\ref{tab:uxtable} shows the number of UX questionnaires assigned to each UX factor, following the definitions of Hinderks et al.~\cite{hinderks2019applicability}. This constitutes the combined findings from the snowballing and database search.

\vspace{-5pt}
\begin{table}[ht]
    \caption{Number of UX questionnaires found for each UX factor in alphabetical order.}
    \label{tab:uxtable}
    \small
    \begin{tabular}{lclclc}
        \hline
        \textbf{UX Factor}                                                       & \textbf{\#questionnaires} & \textbf{UX Factor}                                                  & \textbf{\#questionnaires} & \textbf{UX Factor}                                           & \textbf{\#questionnaires} \\ \hline
        \begin{tabular}[c]{@{}l@{}}Appearance/\\ Attractiveness\end{tabular}     & 34                           & Flexibility                                                         & 14                          & Novelty                                                      & 14                             \\ \hline
        Completeness                                                             & 11                           & Fun                                                                 & 31                           & Originality                                                  & 18                           \\ \hline
        \begin{tabular}[c]{@{}l@{}}Controllability/\\ Dependability\end{tabular} & 39                            & Helpfulness                                                         & 37                          & Relevancy                                                    & 17                           \\ \hline
        Convenience                                                              & 27                          & Identity                                                            & 6                           & \begin{tabular}[c]{@{}l@{}}Pragmatic\\ Quality\end{tabular}  & 6                          \\ \hline
        Craftsmanship                                                            & 27                          & Immersion                                                           & 29                           & Simplicity                                                   & 16                        \\ \hline
        Ease of use                                                              & 64                          & \begin{tabular}[c]{@{}l@{}}Intuitive\\ Operation\end{tabular}       & 23                           & \begin{tabular}[c]{@{}l@{}}Social\\ Influences\end{tabular}  & 20                             \\ \hline
        Efficiency                                                               & 33                        & \begin{tabular}[c]{@{}l@{}}Learnability/\\ Perspicuity\end{tabular} & 35                          & Stimulation                                                  & 20                             \\ \hline
        \begin{tabular}[c]{@{}l@{}}Emotion/\\ Affect\end{tabular}                & 23                             & Loyalty                                                             & 13                          & \begin{tabular}[c]{@{}l@{}}Trust/\\ Credibility\end{tabular} & 27                        \\ \hline
    \end{tabular}
\end{table}
\vspace{-5pt}

\section{Methodology of Expert Study} \label{sec:Methodik}
The goal of this work was to create a catalog of UX metrics that can also measure users' perceptions of human values when using software systems. As explained in \cref{sec:SLR}, we first compiled a list of UX factors and associated questionnaires. The following research questions arise in creating a catalog. 

\begin{singleRQ} {}
    \textbf{RQ1:} What prominent connections between UX factors and the ten basic human values of Schwartz are recognized by experts in the fields?
\end{singleRQ}

Since there are many questionnaires, connections between UX factors and human values should first be discussed with experts. For the purposes of our study, we define a connection broadly as a positive or negative influence in either direction. We can deduce two things from the answers to \textbf{RQ1}. (1) UX  metrics that may be suitable for measuring human values, and (2) UX factors that could influence human values and vice versa.
 
\begin{singleRQ} {}
    \textbf{RQ2:} Can patterns be identified when examining possible connections between human values and UX factors?
\end{singleRQ}

To better assess what dependencies might exist between UX factors and human values, we examine whether patterns emerge in the connections identified by the experts. For example, we investigate whether the connected UX factors are distributed in such a way that the further apart they are, the greater the potential for conflict, which would align with the human value model by Schwartz~\cite{schwartzOverviewSchwartzTheory2012h}, or if the same UX factors could influence opposing human values. In the latter case, this could indicate both a positive and a negative influence. \textbf{RQ2} aims to formulate such hypotheses.

\subsection{Study Design} %4 Seiten
\begin{figure}[ht]
    \centering
    \adjustbox{trim=2cm 4.5cm 2cm 0cm, keepaspectratio, clip, width=\columnwidth}{%
        \includegraphics[page=1]{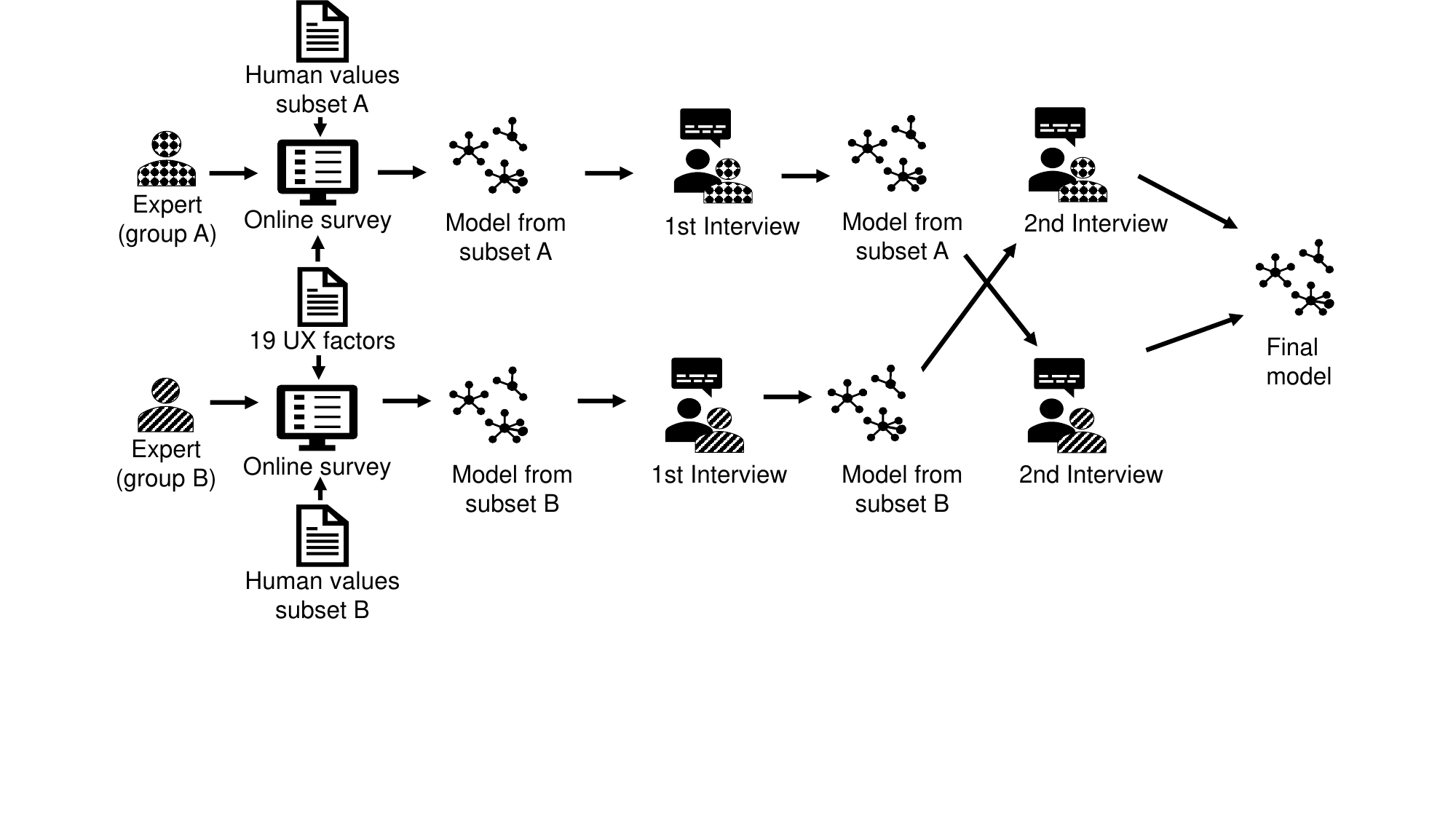}%
    }%
    \caption{Overview of the study design for mapping UX factors to human values with experts. The design includes two parallel studies for participant groups A and B. 
    %Subset A comprises the human values \textit{Power}, \textit{Achievement}, \textit{Stimulation}, \textit{Hedonism}, and \textit{Self-Direction}. Subset B includes the human values \textit{Universalism}, \textit{Benevolence}, \textit{Conformity}, \textit{Tradition}, and \textit{Security}.
    }
    \label{fig:studydesign}
\end{figure}

This study aims to identify possible connections between UX factors and human values, as defined by Schwartz~\cite{schwartzOverviewSchwartzTheory2012h}, through expert input. For our set of UX factors, we adapted the list provided by Hinderks et al.~\cite{hinderks2019applicability}. We based this adaptation on the findings of a preceding study~\cite{schmöe2026erarbeitung}. For our study, we filtered out those UX factors with few identified metrics and kept only those likely to have suitable UX metrics for human values. In particular, we excluded \textit{Stimulation}, \textit{Pragmatic Quality}, \textit{Relevancy}, \textit{Identity}, and \textit{Completeness}. We used the remaining 19 UX factors in our expert study (cf. Figure~\ref{fig:studydesign}). \autoref{fig:studydesign} provides an overview of our study design. To avoid overwhelming participants, we split the workload into two groups. The study design therefore includes two parallel studies: one for participant group A and one for group B. Group A completed the survey on the values (\textit{Power}, \textit{Achievement}, \textit{Stimulation}, \textit{Hedonism}, and \textit{Self-Direction}). Group B was surveyed on the remaining five human values according to Schwartz~\cite{schwartzOverviewSchwartzTheory2012h} (\textit{Universalism}, \textit{Benevolence}, \textit{Conformity}, \textit{Tradition}, and \textit{Security}).
 
The study began with a survey, allowing participants to familiarize themselves with bridging human values and UX metrics at their own pace. Based on the responses, we created models depicting the connections participants observed. We built the models using the graphical tool tldraw\footnote{https://www.tldraw.com}. From these, we created a consolidated model for each group. We then used each participant's model as a basis for discussion during the first semi-structured interview. 
We also created a model for each participant that illustrates how their model differs from the group-level model combining all participants' responses. The models, adjusted based on the first interview responses, were then recombined for each group for the second interview. However, during the final interview, we presented this model to the group that had previously discussed a different set of human values. We used the last interview’s responses to create a consolidated model of all human values. For both rounds of semi-structured interviews, the appointments were divided between two authors. Our supplementary material provides all survey questions and both interview guidelines~\cite{schmid_droste_deters_schneider_2026}.

\textbf{Online survey}
All participants completed an online questionnaire distributed through LimeSurvey\footnote{https://www.limesurvey.org} at the start of the study. First, participants received a brief introduction to the topic and consented to have their responses processed. Next, they answered demographic questions about their experience in UX and human values. Finally, the core task was to indicate whether a connection seemed plausible between each of the five human values assigned to their group and all 19 UX factors. For example, participants in group A were asked: “In your opinion, which of the following UX factors directly connect to or influence the human value POWER (social power, authority, wealth)?" 
%For each question, we provided a general explanation of human values and UX. 
Each question included a definition~\cite{lindeman2005measuring} of the human value. The response options were presented in a multiple-choice format. The answering options included all 19 UX factors (including an explanation of each factor~\cite{deters2024x}) and the option \textit{None}.

\textbf{1st Interview}
The first semi-structured interview consisted of an introduction and two tasks. First, participants consented to the interview being recorded. After a brief greeting and a recap of the study’s purpose, we introduced the tool participants used to complete the subsequent tasks. 
%The tool tldraw allows multiple people to interactively edit models. We chose this tool because it is open source and requires no registration for creators or participants. In addition, both the interviewer and the interview participant needed access to the model during the interview so the interviewer could make adjustments in case of a technical glitch or if the participant did not wish to edit the model themselves.
The goal of the first semi-structured interview was to obtain more detailed feedback from the experts on why they do or do not see connections between certain human values and UX factors. After they had thoroughly explained their own opinions, we wanted to present other participants' responses without influencing them. To do this, all participants completed the same two tasks.

\begin{enumerate}[label=\textbf{\arabic*. Task:}, leftmargin=1.2cm, align=left]
    \item All participants were shown a model illustrating the connections between human values and UX factors that they had identified in the survey. They were then asked to explain why they considered these particular connections to be likely. Participants could remove or add connections as they saw fit.
    \item All participants were shown a consolidated model. The displayed connections were color-coded in three ways: (1) more than half of their own group suggested them, (2) less than half of their own group suggested them, and (3) other participants suggested them, not themselves. Participants were then asked to focus on connections they had not suggested themselves. Participants were free to remove or add connections to their model as they saw fit.
\end{enumerate}

\textbf{2nd Interview}
The second semi-structured interview followed the same structure as the first. The purpose of the second interview was to discuss human values from the previously unknown subset. To that end, we showed the experts the consolidated model of prominent connections identified by the other group. Some participants were therefore confronted with many connections in task 1. Thus, we gave task 2 only if the 30-minute limit had not elapsed or participants still wanted to complete it. As a result, half of the participants did not complete the second task of the second interview. 
 
\begin{enumerate}[label=\textbf{\arabic*. Task}, leftmargin=1.2cm, align=left, labelsep=0pt]
    \item\textbf{:} Each participant was shown the summarized model from the other human values group. Participants were then asked to note which connections they agreed with, which they would remove, and which were still missing.
    \item\textbf{ (optional):} Participants were shown the revised version of their group's consolidated model and, as in task 2 of the first interview, were again asked whether they wanted to add or remove connections to their own model.
\end{enumerate}
 
\subsection{Participants' Demography}
We recruited individuals with expertise in UX or human values through convenience sampling via personal connections. \autoref{tab:participants} summarizes the demographics of the six experts who participated in our study. The human value groups were initially assigned randomly. However, as shown in \cref{tab:participants}, experience in the fields and gender are evenly distributed across the two groups. Almost all participants have at least two years of experience in one of the two subject areas. One exception exists who has little experience with human values as defined by Schwartz~\cite{schwartzOverviewSchwartzTheory2012h}. However, she has experience with values and emotions in a clinical context, which is why we included her anyway.

\begin{table}[ht]
    \centering
    \caption{Overview of the surveyed and interviewed experts' experience (exp.), by group.}
    \label{tab:participants}
    \setlength{\tabcolsep}{5pt}
    \begin{tabular}{ccc c ccc}
        \toprule
        \multicolumn{3}{c}{\textbf{Group A ($n=3$)}} & & \multicolumn{3}{c}{\textbf{Group B ($n=3$)}} \\
        \cmidrule(lr){1-3} \cmidrule(lr){5-7}
        \textbf{UX exp.} & \textbf{HV exp.} & \textbf{Gender} & & \textbf{UX exp.} & \textbf{HV exp.} & \textbf{Gender} \\ 
        \midrule
        2--3 years & 2--3 years & f & & 3--4 years & 3--4 years & m \\
        None     & $<$1 year  & f & & $<$1 year  & 2--3 years & m \\
        $>$5 years & $>$5 years & m & & $>$5 yrs & None     & f \\
        \bottomrule
    \end{tabular}
\end{table}

\subsection{Model Creation}
Due to our study design, we had to analyze experts’ responses after each step. We used tldraw to model the survey responses. We grouped all connected UX factors around their human value. This resulted in 6 models, each accounting for only half of the human values. In each participant group, the three models were then merged into a single model. Therefore, all UX factors that were linked to a human value by at least one person were included in the consolidated models. The UX factors were color-coded depending on whether they were mentioned by more or less than half of the experts.

Based on responses from the first interview, we adjusted the models for each participant. Connections could be removed or added. This was done based on the interview transcripts (created with f4\footnote{https://www.audiotranskription.de/f4/}) and the notes taken by the moderator during the interviews. In most cases, participants gave direct answers such as “Yes, I see a connection because...” or “No, I don’t see a connection because...”. Cases in which they expressed uncertainty were counted as agreement. 

After the first interview, the models were consolidated and color-coded again by group. Although the second interview presented participants with the other group’s model, both evaluations were identical. Here, too, we adjusted the models based on participants’ responses. To enable clearer analysis of the responses—especially how often individual connections were mentioned—we converted the final models into a matrix showing, for each connection and participant, whether the expert sees a connection. Two authors reviewed the mapping of the final models into the matrix. Finally, the models of all participants, who had now each been surveyed on all ten human values, were combined into one model. 

All models are available in the supplementary materials~\cite{schmid_droste_deters_schneider_2026}.

\section{Results} \label{sec:Results}% 3 Seiten 
\subsection{Expert Perception of UX Factor -- Human Value Connections (RQ1)}
\begin{figure}[ht]
    \centering
    \adjustbox{trim=0cm 0cm 3cm 0cm, keepaspectratio, clip, width=\columnwidth}{%
        \includegraphics[page=1]{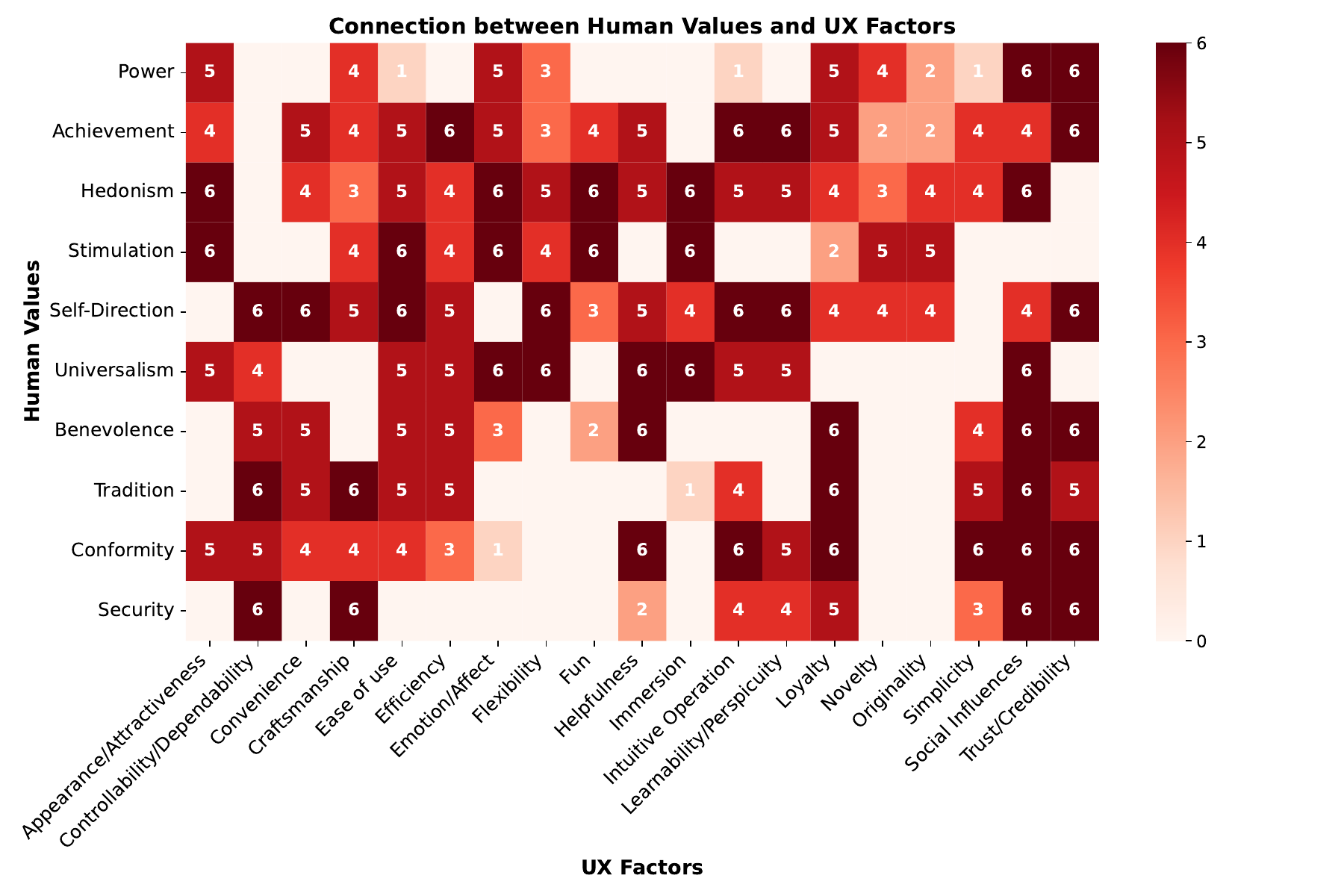}%
    }%
    \caption{Overview of the connections between UX factors and human values identified by the six experts, shown as a heat map. The intensity of red indicates how many experts identified each individual connection between a single human value and UX factor.}%
    \label{fig:heatmap}
\end{figure}

\Cref{fig:heatmap} provides an overview of all connections identified between the 19 UX factors and the ten human values after the final round of interviews. To make frequent connections easy to recognize, we report all expert-identified connections simultaneously as a heat map. The red shade indicates how many of the six experts consider a connection likely.
No UX factor or human value has zero connections; each has at least one connection mentioned by at least one person. Human values have between 9 (\textit{Security}) and 17 (\textit{Hedonism}, \textit{Achievement}) connections that were mentioned by at least one expert. Notably, connections to \textit{Universalism}, although there are  relatively few, had a very high level of consensus among the experts. Conversely, for \textit{Power}, only 11 connections were identified, but nearly half were not mentioned by the majority.
UX factors have between five (\textit{Originality}, \textit{Novelty}, \textit{Immersion}, \textit{Fun}) and nine (\textit{Social Influence}, \textit{Loyalty}, \textit{Ease of Use}) connections that were mentioned by at least one person. \textit{Trust/Credibility} and \textit{Social Influence} stand out in particular here, as almost all possible connections, with one or two exceptions, were identified by all participants. Additionally, the connection to the UX factors \textit{Novelty} and \textit{Originality} appears particularly weak. Not a single connection between them and a human value was identified by all experts.

\begin{singleRQ} {}
    \textbf{Finding 1:} All experts unanimously recognized several prominent connections between UX factors and human values. However, the number of such connections is unevenly distributed across the ten human values.
\end{singleRQ}

\subsection{Pattern Analysis of Human Value -- UX Factor Connections (RQ2)}
\begin{figure}[ht]
    \centering
    \adjustbox{trim=0cm 18cm 0cm 0cm, keepaspectratio, clip, width=\columnwidth}{%
        \includegraphics[page=6]{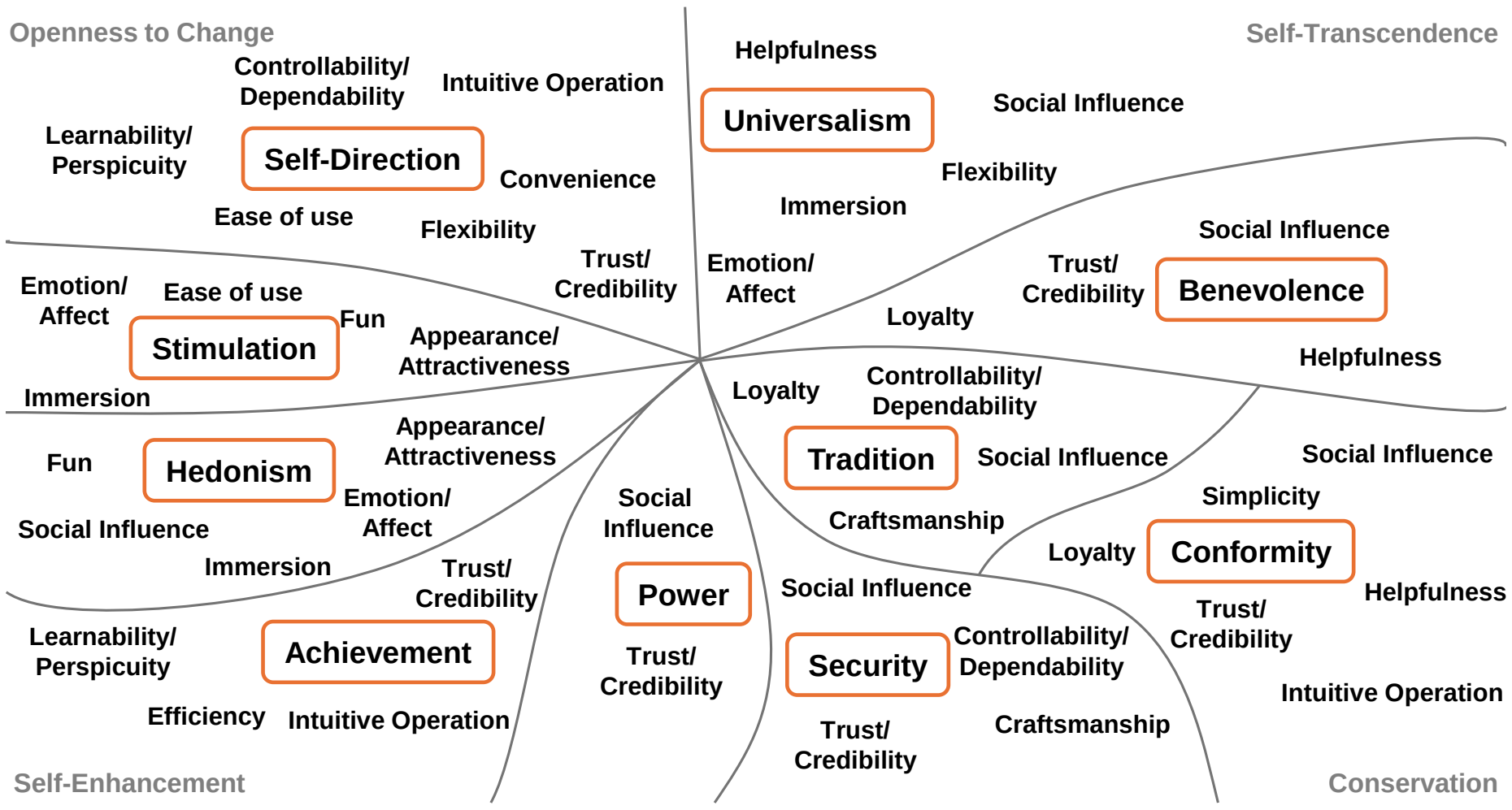}%
    }%
    \caption{Overview of the connections between human values (circled in orange\raisebox{0pt}{$\,\color{orange!80}\blacksquare$}) and UX factors agreed upon by all participants, arranged and divided into the four value dimensions (\textit{Openness to Change}, \textit{Self-Transcendence}, \textit{Conservation}, \textit{Self-Enhancement}) according to Schwartz~\cite{schwartzOverviewSchwartzTheory2012h}.}
    \label{fig:modell}
\end{figure}

Because the experts did not agree on all connections, \cref{fig:modell} shows the most prominent connections between UX factors and human values that all experts recognized. The human values are arranged according to Schwartz’s human values model~\cite{schwartzOverviewSchwartzTheory2012h}. The distance between the human values provides insight into their potential for conflict. This creates four opposing dimensions: \textit{Openness to Change}, \textit{Self-Transcendence}, \textit{Conservation}, and \textit{Self-Enhancement}. The UX factors related to a specific human value are organized around it. Their distance from a human value or other UX factors is not meaningful.
The experts found no unanimous connection between any human value and the UX factors \textit{Originality} or \textit{Novelty}. They therefore do not appear in \cref{fig:modell}. \textit{Social Influence} (7) and \textit{Trust/Credibility} (6) have more than twice as many connections as all other UX factors. The other UX factors have between one and three connections. \textit{Self-Direction} has the most connections overall. However, experts agreed most on connections for \textit{Universalism} and \textit{Stimulation}. \textit{Power} (2) has the fewest connections of any human value. Its associated dimension, \textit{Self-Enhancement}, also has the fewest connections.
For the most part, UX factors cluster into opposing groups in alignment with opposing human values. For example, \textit{Self-Direction: Flexibility} and \textit{Tradition: Craftsmanship}. Exceptions include \textit{Social Influence} and \textit{Trust/Credibility}, which appear across all dimensions.
%, and \textit{Intuitive Operation} and \textit{Controllability/Dependability}, which overlap only in the dimensions of \textit{Openness to Change} and \textit{Conservation}.

\vspace{-10pt}
\begin{singleRQ} {}
    \textbf{Finding 2:} UX factors cluster into opposing groups based on their corresponding human values, similar to Schwartz's basic human value model.
\end{singleRQ}
\vspace{-10pt}

\section{Discussion} \label{sec:Discussion}%1 Seite 
Our work is a first step toward finding suitable UX metrics for measuring human values in software. The individual expert interviews aimed to investigate which connections between UX factors and human values experts consider likely. The connections that experts unanimously identified lay the foundation for future research.
 
\subsection{Consensus and Divergence on UX Factor -- Human Value Connections (RQ1)}
One thing that stood out in the interviews was that most experts were very confident about specific connections between a UX factor and human value. At the same time, some experts repeatedly suggested that, if they really set their minds to it, they could explain how each UX factor and each human value influence one another.

\begin{summary}
    \textbf{Participant:} ``\textit{Nah, I'll stick to \textit{Ease of Use} [as a connection to Stimulation]. I will die on this hill.}''
\end{summary}
\vspace{-3pt}

\begin{summary}
    \textbf{Participant:} ``\textit{I'd also stick to the idea that I could tell a story about the others [UX factors] to explain why that would be a connection [to a specific human value].}''
\end{summary}
\vspace{-3pt}

Participants were asked to list only connections which they perceive as direct influence in one direction or the other. Therefore, connections mentioned by few or no experts in \cref{fig:heatmap} might still represent mutual influence. However, these influences appear to be very weak or only indirect. \textit{Universalism} stands out, since although a connection was identified for only 11 of the 19 UX factors, most respondents consistently mentioned it. This may indicate a strong connection or significant influence. The experts identified the most connections to UX factors for \textit{Achievement} and \textit{Hedonism}. This finding aligns with Van der Heijden~\cite{vanderheijdenUserAcceptanceHedonic2004b}, who examined which UX factors best predict user acceptance of hedonic systems. \textit{Ease of Use} and \textit{Enjoyment} were the most important predictors~\cite{vanderheijdenUserAcceptanceHedonic2004b}. Although the former was linked to \textit{Hedonism} by only five out of six participants, it was unanimously linked to \textit{Stimulation}. \textit{Enjoyment}, in the form of \textit{Fun}, \textit{Appearance}, and \textit{Immersion}, was linked by all experts to both \textit{Stimulation} and \textit{Hedonism}.

\subsection{Implications of Human Value -- UX Factor Patterns (RQ2)}
The most interesting aspect of examining the distribution of UX factors across the various human values shown in \cref{fig:modell} is that, for the most part, conflicting UX factors were associated with opposing human values. For example, \textit{Self-Direction: Flexibility} and \textit{Tradition: Craftsmanship}. Some experts in our study have also noted this.

 \begin{summary}
    \textbf{Participant:} ``\textit{Well, to me, Loyalty has absolutely nothing to do with Stimulation.}''
\end{summary}
\vspace{-5pt}

At the same time, some UX factors have been linked to multiple human values—links that one might expect to be contradictory. This is the case, for example, with the links between \textit{Self-Direction: Controllability/Dependability} and \textit{Tradition: Controllability/Dependability}. One possible explanation is that the perspective changes. On the one hand, the user wants to have control over how they interact with or use a system. On the other hand, a user may want to have control over others, for example, as a system administrator. Because human values are positioned based on their potential to conflict, this could also offer insight into potential conflicts among UX factors. These results align with those of Santos et al.\cite{santosoImportanceUserExperience2018a}, who examined the importance of various UX factors by system. They found that users prefer different UX factors in task-oriented and hedonistic applications~\cite{santosoImportanceUserExperience2018a}. When selecting relevant UX factors for software design, the overview of the links between human values and UX factors could therefore also predict conflicts between UX factors and within individual UX factors.

\subsection{Future Work}
The connections and patterns shown in \cref{fig:modell} provide an initial insight into the relationships between UX factors and human values. However, future work should focus on two points in particular. (1) The suitability of specific questionnaires associated with UX factors for measuring human values in software. Not all questionnaires listed in \cref{tab:uxtable} are equally detailed. It remains to be seen which identified questionnaires are suitable for measurement. 
(2) The influence of UX factors and human values on one another. In our study, experts agreed on some connections between UX factors and human values. They do not necessarily indicate whether the connection is reinforcing or detrimental, as seen in conflicting human values and their links to the same UX factor.

\section{Threats to Validity} \label{sec:Threats}%HD/JD inkl. Data/Acknowldegement/Conclusion 1 Seite
We discuss the threats to validity of our research according to Wohlin et al.~\cite{Wohlin2012}.

\textit{Construct Validity.}
The concepts of human values and UX factors are abstract, vague, and somewhat subjective, which can lead participants to interpret them differently. Some experts were familiar with only one of the two fields. This may have led to classifications being made based on incorrect or subjective assumptions. To counteract this threat, we provided definitions for each human value and UX factor. In addition, we focused our interpretation on the connections identified unanimously to reduce subjectivity. 
%In addition, we excluded 5 UX factors from the analysis. It is possible that connections between these UX factors and human values could have been identified, but we cannot provide any conclusions on this matter.

\textit{Internal Validity.}
The study design is prone to conformity bias, as experts reviewed other experts during the interviews and were then more likely to agree with the consensus. In addition, when merging the models, we only excluded UX factors in cases of explicit disagreement. To counteract this bias, we began with a survey in which participants could reflect on the topic without interference, and we encouraged the experts to justify their decisions rather than simply agreeing with the others. Interviews are generally prone to interview bias, especially when suggestive questions are asked. To counteract this bias, we created an interview guide, which we provide in our supplementary material~\cite{schmid_droste_deters_schneider_2026}.

\textit{External Validity.}
Due to the small number of participants, the generalizability of the results is limited. Since we observed a kind of saturation in the interview results, we are confident the most important connections have been identified. In addition, the study included only European participants. Because cultural differences can have an impact, particularly for concepts such as human values or UX, our results cannot be applied to the entire population.

\textit{Conclusion Validity.}
We have not drawn any concrete conclusions, but rather view the results as a means to formulate hypotheses for future research. 

\section{Conclusion}
As software interactions and options increase, user-centered aspects like human values and user experience are becoming more important. A study by Schmid et al.~\cite{HowValueAwareSchmid2026} found that many practitioners interested in integrating human values into development mainly rely on UX methods. Because there are currently more methods for identifying human values than for measuring them~\cite{shahinOperationalizingHumanValues2022b}, this study investigated a possible connection between UX factors and human values. If such a connection exists, established UX metrics could potentially be used to measure human values in software. In a literature review, we first compiled a list of questionnaires to measure UX factors. Afterward, we conducted a study with six experts to investigate potential connections. 
We draw two major findings from our results. (1) The experts saw several connections between UX factors and human values. However, these links are not evenly distributed across all value dimensions. The range of questionnaire options for measuring human values in software design appears to vary. Furthermore, there are also human values for which few unanimous connections could be found. Other metrics may be necessary for measuring these human values. (2) UX factors cluster into opposing groups based on their corresponding human values, similar to Schwartz’s model. Consequently, some UX factors align with only one dimension. This suggests that opposing UX factors are contradictory or, at the very least, highly prone to conflict. 

Based on our findings, we can now examine more closely which UX questionnaires are best suited to measuring which human values. Our analysis of the patterns in the distribution of connections reveals that some UX factors are linked to multiple human values. In these cases, we must investigate whether these UX factors affect all human values equally or whether the effect is positive in some cases and negative in others.
Our work therefore represents a first step toward developing metrics for measuring human values in software systems. Through the identified connections to UX factors, we have also paved the way for linking the development of value-aware software with the development of UX-focused software, facilitating the transition for interested practitioners.

\section{Data Availability Statement}
The sources for all identified metrics, the study materials (interview guide and interview materials), anonymized survey results, all models developed during the interviews, and the model analysis are openly available in our supplementary materials on Figshare at \url{https://figshare.com/s/2f59f5fd7a83bebf4f88} under a CC-BY 4.0 license.

\section*{Acknowledgment}
%SoftExplain?
The authors used DeepL and Grammarly to improve the language of this work.

\bibliographystyle{IEEEtran}
\bibliography{references.bib}

@article{schwartzOverviewSchwartzTheory2012h,
  title = {An {{Overview}} of the {{Schwartz Theory}} of {{Basic Values}}},
  author = {Schwartz, Shalom},
  year = {2012},
  journal = {Online Readings in Psychology and Culture},
  shortjournal = {Online Read. Psychol. Cult.},
  volume = {2},
  number = {1},
  issn = {2307-0919},
  doi = {10.9707/2307-0919.1116}
}

@article{hinderks2019applicability,
  title={Applicability of User Experience and Usability Questionnaires.},
  author={Hinderks, Andreas and Winter, Dominique and Schrepp, Martin and Thomaschewski, J{\"o}rg},
  journal={J. Univers. Comput. Sci.},
  volume={25},
  number={13},
  pages={1717--1735},
  year={2019}
}

@inproceedings{wohlin2014guidelines,
  title={Guidelines for snowballing in systematic literature studies and a replication in software engineering},
  author={Wohlin, Claes},
  booktitle={Proceedings of the 18th international conference on evaluation and assessment in software engineering},
  pages={1--10},
  year={2014}
}

@article{shahinOperationalizingHumanValues2022b,
  title = {Operationalizing {{Human Values}} in {{Software Engineering}}: {{A Survey}}},
  shorttitle = {Operationalizing {{Human Values}} in {{Software Engineering}}},
  author = {Shahin, Mojtaba and Hussain, Waqar and Nurwidyantoro, Arif and Perera, Harsha and Shams, Rifat and Grundy, John and Whittle, Jon},
  year = {2022},
  journal = {IEEE Access},
  issn = {2169-3536},
  doi = {10.1109/ACCESS.2022.3190975},
  urldate = {2025-09-26}
}

@INPROCEEDINGS{HowValueAwareSchmid2026,
  author={Schmid, Elisa and Deters, Hannah and Herrmann, Marc and Schneider, Kurt},
  booktitle={2026 IEEE 34th International Requirements Engineering Conference}, 
  title={How Value-Aware is the Software Industry?}, 
  year={2026},
  volume={},
  number={},
  doi={10.1109/RE68928.2026.00031}
}

@inproceedings{wohlrabSupportingValueAwareSoftware2025,
  title = {Supporting {{Value-Aware Software Engineering Through Traceability}} and~{{Value Tactics}}},
  booktitle = {Product-{{Focused Software Process Improvement}}},
  author = {Wohlrab, Rebekka and Herrmann, Marc and Lazik, Christopher and Wyrich, Marvin and Nunes, Inês and Schneider, Kurt and Gren, Lucas and Heinrich, Robert},
  editor = {Pfahl, Dietmar and Gonzalez Huerta, Javier and Klünder, Jil and Anwar, Hina},
  year = {2025},
  pages = {368--376},
  publisher = {Springer Nature Switzerland},
  location = {Cham},
  doi = {10.1007/978-3-031-78386-9_27},
  isbn = {978-3-031-78386-9},
  langid = {english}
}

@article{Hassenzahl2006User,
    title       = {User Experience--A Research Agenda},
    author      = {Hassenzahl, Marc
                    and Tractinsky, Noam},
    journal     = {Behaviour \& Information technology},
    volume      = {25},
    number      = {2},
    pages       = {91--97},
    year        = {2006},
    doi         = {10.1080/01449290500330331},
}

@incollection{Hassenzahl2014User,
    author      = {Hassenzahl, Marc},
    title       = {User Experience and Experience Design},
    booktitle   = {The Encyclopedia of Human-Computer Interaction (2nd Edition)},
    year        = {2014},
    publisher   = {The Interaction Design Foundation}
}

@misc{Nielsen2017A100-Year,
    author      = {Nielsen, Jakob},
    title       = {A 100-Year View of User Experience},
    year        = {2017},
    howpublished= {\url{https://www.nngroup.com/articles/100-years-ux/}},
    note = {Accessed: 2024-07-18}
}

@article{Allam2013User,
    author      = {Allam, A. H.
                    and Hussin, Ab Razak Che 
                    and Dahlan, Halina Mohamed},
    title       = {User Experience: Challenges and Opportunities},
    journal     = {Journal of Information Systems Research and Innovation},
    year        = {2013}
}

@inproceedings{Lachner2016Quantified,
    author      = {Lachner, Florian
                    and Naegelein, Philipp
                    and Kowalski, Robert
                    and Spann, Martin
                    and Butz, Andreas},
    title       = {{Quantified UX: Towards a Common Organizational Understanding of User Experience}},
    booktitle   = {Proceedings of the 9th Nordic Conference on Human-Computer Interaction (NordiCHI 2016)},
    year        = {2016},
    doi         = {10.1145/2971485.2971501}
}

@inproceedings{deters2024x,
  title={The x factor: On the relationship between user experience and explainability},
  author={Deters, Hannah and Droste, Jakob and Hess, Anne and Kl{\"o}s, Verena and Schneider, Kurt and Speith, Timo and Vogelsang, Andreas},
  booktitle={Proceedings of the 13th Nordic Conference on Human-Computer Interaction},
  pages={1--12},
  year={2024}
}

@inproceedings{Alves2014State,
    author      = {Alves, Rui
                    and Valente, Pedro
                    and Nunes, Nuno Jardim},
    title       = {The State of User Experience Evaluation Practice},
    booktitle   = {Proceedings of the 8th Nordic Conference on Human-Computer Interaction: Fun, Fast, Foundational (NordiCHI 2014)},
    location    = {Helsinki, Finland},
    year        = {2014},
    publisher   = {Association for Computing Machinery},
    doi         = {10.1145/2639189.2641208}
}

@article{lindeman2005measuring,
  title={Measuring values with the short Schwartz's value survey},
  author={Lindeman, Marjaana and Verkasalo, Markku},
  journal={Journal of personality assessment},
  volume={85},
  number={2},
  pages={170--178},
  year={2005},
  publisher={Taylor \& Francis}
}

@mastersthesis{schmöe2026erarbeitung,
  title={{Erarbeitung eines Modells für die Bewertung von Software-Erklärungen durch User-Experience Metriken}},
  author={Schmöe, Carola},
  year={2026},
  school={Leibniz University Hannover, Germany},
  type={Bachelor's thesis}
}

@inproceedings{santosoImportanceUserExperience2018a,
  title = {Importance of {{User Experience Aspects}} for {{Different Software Product Categories}}},
  booktitle = {User {{Science}} and {{Engineering}}},
  author = {Santoso, Harry Budi and Schrepp, Martin},
  year = {2018},
  publisher = {Springer},
  doi = {10.1007/978-981-13-1628-9_21},
  isbn = {978-981-13-1628-9},
  langid = {english}
}

@article{vanderheijdenUserAcceptanceHedonic2004b,
  title = {User {{Acceptance}} of {{Hedonic Information Systems}}},
  author = {{van der Heijden}, Hans},
  year = 2004,
  journal = {MIS Quarterly},
  volume = {28},
  number = {4},
  eprint = {25148660},
  eprinttype = {jstor},
  pages = {695--704},
  publisher = {Management Information Systems Research Center, University of Minnesota},
  issn = {0276-7783},
  doi = {10.2307/25148660},
  urldate = {2026-11-05}
}

@article{whittleCaseHumanValues2021f,
  title = {A {{Case}} for {{Human Values}} in {{Software Engineering}}},
  author = {Whittle, Jon and Ferrario, Maria Angela and Simm, Will and Hussain, Waqar},
  year = {2021},
  journal = {IEEE Software},
  shortjournal = {IEEE Softw.},
  volume = {38},
  number = {1},
  pages = {106--113},
  issn = {0740-7459, 1937-4194},
  doi = {10.1109/MS.2019.2956701},
  urldate = {2025-09-26},
  langid = {english}
}

@INPROCEEDINGS{pfisterHM-Req2026,
  author={Pfister, Zoe and Breu, Ruth and Vierhauser, Michael},
  booktitle={2026 IEEE 34th International Requirements Engineering Conference (RE)}, 
  title={HM-Req: A Framework for Embedding Values within CPS Human Monitoring Requirements}, 
  year={2026},
  volume={},
  number={},
  pages={1-13},
  doi={10.1109/RE68928.2026.00015}}

@incollection{friedmanValueSensitiveDesign2013c,
  title = {Value {{Sensitive Design}} and {{Information Systems}}},
  booktitle = {Early Engagement and New Technologies: {{Opening}} up the Laboratory},
  author = {Friedman, Batya and Kahn, Peter H. and Borning, Alan and Huldtgren, Alina},
  year = 2013,
  volume = {16},
  pages = {55--95},
  publisher = {Springer Netherlands},
  doi = {10.1007/978-94-007-7844-3_4},
  urldate = {2025-09-26},
  isbn = {978-94-007-7843-6 978-94-007-7844-3},
  langid = {english}
}

@article{maherDiagnosingChangingOrganizational2000,
  title = {Diagnosing and {{Changing Organizational Culture}}: {{Based}} on the {{Competing Values Framework}}},
  shorttitle = {Diagnosing and {{Changing Organizational Culture}}},
  author = {Maher, Michelle A.},
  year = 2000,
  journal = {Journal of Organizational Change Management},
  volume = {13},
  issn = {0953-4814},
  doi = {10.1108/jocm.2000.13.3.300.1},
  urldate = {2026-05-22}
}

@article{sjokvistElicitingHumanValues2019f,
  title = {Eliciting {{Human Values}} by {{Applying Design Thinking Techniques}} in {{Systems Engineering}}},
  author = {Sj{\o}kvist, Nina Marie and Kj{\o}rstad, Marianne},
  year = 2019,
  journal = {INCOSE International Symposium},
  volume = {29},
  issn = {2334-5837, 2334-5837},
  doi = {10.1002/j.2334-5837.2019.00615.x},
  urldate = {2025-09-26}
}

@inproceedings{winterMeasuringHumanValues2018c,
  title = {Measuring Human Values in Software Engineering},
  booktitle = {Proceedings of the 12th {{ACM}}/{{IEEE International Symposium}} on {{Empirical Software Engineering}} and {{Measurement}}},
  author = {Winter, Emily and Forshaw, Steve and Ferrario, Maria Angela},
  year = 2018,
  month = oct,
  pages = {1--4},
  publisher = {ACM},
  address = {Oulu Finland},
  doi = {10.1145/3239235.3267427},
  urldate = {2025-09-26},
  isbn = {978-1-4503-5823-1},
  langid = {english}
}

@inproceedings{iqbalIdentificationHumanValues2024a,
  title = {Identification of Human Values from Goal Models},
  booktitle = {Proceedings of the 2024 {{IEEE}}/{{ACM}} 17th {{International Conference}} on {{Cooperative}} and {{Human Aspects}} of {{Software Engineering}}},
  author = {Iqbal, Tahira and Taveter, Kuldar and Strenze, Tarmo and Hussain, Waqar and Haggag, Omar and Matthews, John Alphonsus and Piirisild, Anu},
  year = 2024,
  month = apr,
  pages = {24--35},
  publisher = {ACM},
  address = {Lisbon Portugal},
  doi = {10.1145/3641822.3641879},
  urldate = {2025-09-26},
  isbn = {979-8-4007-0533-5},
  langid = {english}
}

@article{schmidTranslatingHumanValues2027,
  title = {Translating Human Values into Requirements},
  author = {Schmid, Elisa and Herrmann, Marc and Schneider, Kurt},
  year = 2027,
  month = feb,
  journal = {Journal of Systems and Software},
  volume = {244},
  issn = {0164-1212},
  doi = {10.1016/j.jss.2026.113084},
  urldate = {2026-11-05}
}

@inproceedings{detweilerValueStoriesPuttingc,
  title = {Value {{Stories}}: {{Putting Human Values}} into {{Requirements Engineering}}},
  booktitle = {{{REFSQ Workshops}}},
  author = {{Christian A. Detweiler and Maaike Harbers}},
  year = 2014,
  pages = {2--11},
  publisher = {Springer}
}

@article{nurkkaCapturingUsersPerceptions2009,
  title = {Capturing Users' Perceptions of Valuable Experience and Meaning},
  author = {Nurkka, Piia and Kujala, Sari and Kemppainen, Kirsi},
  year = 2009,
  journal = {Journal of Engineering Design},
  volume = {20},
  publisher = {Taylor \& Francis},
  issn = {0954-4828},
  doi = {10.1080/09544820903158835},
  urldate = {2026-11-06}
}

@misc{Wohlin2012,
	author = {Wohlin, Claes and Runeson, Per and Höst, Martin and Ohlsson, Magnus and Regnell, Björn and Wesslén, Anders},
    title = "Experimentation in software engineering",
	isbn = "3642290434, 9783642432262, 9783642290435",
	publisher = "Springer; ",
	address = "Heidelberg",
	year = "2012",
}

@article{guidaraLessonsVolkswagenEmissions2025,
  title = {Lessons from the {{Volkswagen}} Emissions Scandal: {{A}} Literature Review},
  shorttitle = {Lessons from the {{Volkswagen}} Emissions Scandal},
  author = {Guidara, Achraf},
  year = 2025,
  journal = {Responsible Business Review},
  volume = {1},
  number = {1},
  pages = {17},
  urldate = {2026-11-12},
  langid = {english}
}

@misc{schmid_droste_deters_schneider_2026, 
title={{Supplementary material for Bridging Human Values and UX Metrics through Expert Perspectives}}, 
url={https://figshare.com/s/2f59f5fd7a83bebf4f88}, 
abstractNote={<p dir="ltr">This supplementary material contains the study materials used for the paper "Bridging Human Values and UX Metrics through Expert Perspectives", the study results, and the results of the analyses. Data that could reveal participants' identities, such as raw interview transcripts, are not included. The supplementary material is intended to enable the reproduction of the study (i.e., the study materials) and to provide a better understanding of the study’s results (i.e., the study’s (interim) results and analyses).</p><p><br></p>}, 
publisher={figshare}, 
author={anonymous}, 
year={2026}, 
month={Nov} }

\end{document}